\documentclass[11pt,a4paper]{article}

\usepackage[top=22mm,bottom=24mm,left=25mm,right=25mm,headheight=14pt,headsep=6mm,footskip=11mm]{geometry}
\usepackage[utf8]{inputenc}
\usepackage[T1]{fontenc}
\usepackage{amsmath,amssymb,amsthm}
\usepackage{newtxtext,newtxmath}
\usepackage[default]{sourcesanspro}
\usepackage{microtype,graphicx,booktabs,xcolor,authblk,titlesec,caption,fancyhdr}
\usepackage[numbers,sort&compress]{natbib}

\usepackage{hyperref}
\usepackage{cleveref}
\definecolor{ink}{HTML}{15383E}
\definecolor{muted}{HTML}{435A60}
\definecolor{accent}{HTML}{007C83}
\definecolor{rulegray}{HTML}{B6D3D3}
\hypersetup{colorlinks=true,linkcolor=accent,citecolor=accent,urlcolor=accent,
 pdftitle={HOST-CT: lesion-aware holistic organ-structured tokens for compact CT representations}}
\titleformat{\section}{\large\sffamily\bfseries\color{ink}}{\thesection}{.65em}{}
\titleformat{\subsection}{\normalsize\sffamily\bfseries\color{ink}}{\thesubsection}{.65em}{}
\titleformat{\subsubsection}{\normalsize\bfseries\color{ink}}{\thesubsubsection}{.65em}{}
\titlespacing*{\section}{0pt}{2.0ex plus .5ex minus .2ex}{.7ex}
\titlespacing*{\subsection}{0pt}{1.6ex plus .4ex minus .2ex}{.5ex}
\fancypagestyle{plain}{\fancyhf{}\fancyfoot[R]{\footnotesize\sffamily\color{muted}\thepage}}
\makeatletter
\renewcommand{\AB@affilnote}[1]{\textsuperscript{\normalfont#1}\,}
\renewcommand{\@maketitle}{%
  \newpage\null\vspace*{-1.5em}%
  \begingroup\setlength{\parskip}{0pt}\setlength{\parindent}{0pt}%
  \raggedright
  
  {\raggedright\sffamily\bfseries\fontsize{28}{29}\selectfont\color{ink}\@title\par}%
  \vspace{.8em}%
  {\sffamily\fontsize{10.5}{13}\selectfont\@author\par}%
  \vspace{1mm}\noindent{\color{accent}\rule{\linewidth}{.8pt}}\par
  \endgroup\vspace{.45em}%
}
\makeatother
\renewenvironment{abstract}{%
\par\vspace{3mm}\noindent{\color{accent}\sffamily\bfseries\small\MakeUppercase{Abstract}}\par
\vspace{1mm}\small\noindent\ignorespaces
}{%
\par\vspace{3mm}\noindent{\color{rulegray}\rule{\linewidth}{.4pt}}\par\vspace{2mm}
}

\newif\ifshowtodos \showtodosfalse

\title{HOST-CT: lesion-aware holistic organ-structured tokens for compact CT representations}
\author[1]{\mbox{Sebastian Ziegelmayer}}
\author[1]{\mbox{Markus Graf}}
\author[1,2]{\mbox{Fabian Drexel}}
\author[1]{\mbox{Jannik L\"ubberstedt}}
\author[1]{\mbox{Zeineb Ben Chaaben}}
\author[1]{\mbox{Johannes Moll}}
\author[1]{\mbox{Maren Frederike Stumpf}}
\author[1]{\mbox{Xiufeng Yang}}
\author[1]{\mbox{Jiawen Wang}}
\author[1,2]{\mbox{Louca Malerba}}
\author[3]{\mbox{Carlo Maurer}}
\author[4]{\mbox{Krischan Braitsch}}
\author[4]{\mbox{Florian Bassermann}}
\author[2,5,6]{\mbox{Daniel R\"uckert}}
\author[1,7,8,9]{\mbox{Keno Bressem}}
\author[1]{\mbox{Lisa Adams}}
\affil[1]{Department of Diagnostic and Interventional Radiology, Klinikum rechts der Isar, TUM University Hospital, School of Medicine and Health, Technical University of Munich, Munich, Germany}
\affil[2]{Chair for AI in Healthcare and Medicine, Technical University of Munich (TUM) and TUM University Hospital, Munich, Germany}
\affil[3]{Department of Medicine II, Klinikum rechts der Isar, TUM University Hospital, School of Medicine and Health, Technical University of Munich, Munich, Germany}
\affil[4]{Department of Medicine III, Klinikum rechts der Isar, TUM University Hospital, School of Medicine and Health, Technical University of Munich, Munich, Germany}
\affil[5]{Munich Center for Machine Learning (MCML), Munich, Germany}
\affil[6]{Department of Computing, Imperial College London, London, UK}
\affil[7]{Institute for Artificial Intelligence in Medicine (IKIM), University Hospital Essen (A\"oR), Essen, Germany}
\affil[8]{Institute of Interventional and Diagnostic Radiology and Neuroradiology, University Hospital Essen, Essen, Germany}
\affil[9]{National Center for Tumor Diseases West, Essen, Germany}
\date{}

\begin{document}
\maketitle

{\footnotesize\color{muted}\noindent\textbf{Correspondence:} Sebastian Ziegelmayer,
\href{mailto:s.ziegelmayer@tum.de}{s.ziegelmayer@tum.de},
Tel. +49 89 4140 7061, Klinikum rechts der Isar, Technical University of Munich,
Ismaninger Str. 22, 81675 Munich, Germany\par}

\begin{abstract}
Foundation models for computed tomography (CT) usually compress an examination into a single
global representation, whereas clinical reading proceeds organ by organ and distinguishes
lesions from unaffected tissue. Here, we present HOST-CT, an anatomy-guided encoder with 5.9
million parameters that represents each of 27 organs and tissues using a lesion token and a
host token. Pretrained on 43,291 CT examinations, HOST-CT performed on par with or better than
image-only foundation models one to two orders of magnitude larger across disease onset,
radiological findings, survival and metastasis in two cohorts. This held when few labelled
examinations were available and when no segmentation was used at inference. Averaging the
organ tokens reduced performance, and an untrained network with the same
organ-wise readout approached the performance of the larger models. The lesion probabilities enabled multi-organ lesion detection with an AUROC of up to 0.83, and in an oncological
cohort the host tokens improved the prediction of survival beyond age, sex, tumour entity and
predicted lesion burden. Our results highlight the value of representing anatomical structure
and pathology separately in medical image representations.
\end{abstract}

\section{Introduction}

Medical foundation models aim to learn general-purpose representations of imaging data that
transfer across clinical tasks with little or no labelled data. For computed tomography (CT),
progress has largely been sought through scale, with encoders of several hundred million
parameters trained on hundreds of thousands to millions of
examinations~\cite{nnfoundation,curia2,fora2026}. Most of these models learn from local
image patches, and how much of the wider anatomical context enters the final representation
is left to the architecture and to the pooling of patch features.
Recent evaluations of CT encoders suggest that focal pathology is underrepresented in such representations, both because global pooling dilutes small findings~\cite{chevli2026bigbright} and because objectives that predict hidden content from its context favour what the context already determines~\cite{tapjepa}.

Radiological reading is organised differently. The body is decomposed into organs and
tissues, and the findings are then recomposed into a picture of the patient as a whole.
Within each organ, the reader looks for focal lesions and for structural changes of the
organ itself, for example atrophy, steatosis or fibrosis. These structural changes carry
information of their own. In cancer, the wasting of muscle and adipose tissue predicts
outcome~\cite{fearon2011cachexia}. A representation of a CT examination should therefore allow for anatomical structuring at the
organ and tissue level and, within each structure, separate focal lesions from the state of
the remaining tissue.

Current CT foundation models represent this structure at most indirectly. Image-only models
learn from patches, sub-volumes or slices by masked reconstruction, contrastive learning or
self-distillation~\cite{nnfoundation,pai2025ctfm,wu2024voco,curia2,tapjepa} and expect
anatomical organisation to emerge implicitly. Vision-language models borrow anatomical guidance from
radiology reports~\cite{blankemeier2024merlin,hamamci2024ctclip,fora2026}, which requires
paired text and describes findings rather than the state of the surrounding tissue.
Recent models make anatomy explicit by grouping tokens by organ~\cite{owt}, encoding
organ-cropped volumes~\cite{totalfm} or conditioning a shared encoder on an
organ~\cite{organlens}, but represent each organ as a single unit.
To our knowledge, no model has separated focal lesions from the remaining tissue within
each organ, and whether anatomical structure can reduce the need for model scale remains unknown.

Here we introduce HOST-CT (Holistic Organ-Structured Tokens), a compact anatomy-guided
encoder with 5.9 million parameters that represents a CT examination as a lesion token and
a host token for each of 27 organs and tissues. It was trained on 43,291 CT examinations
without reports or outcome labels. Evaluated with frozen features, HOST-CT was level with or
better than image-only foundation models with one to two orders of magnitude more parameters
across disease onset, radiological findings, survival and metastasis prediction in two
cohorts. Averaging the organ tokens lowered performance, and an untrained network with the
same organ-wise readout came close to the larger models, which places a large share of the
performance in the anatomical organisation. In an oncological cohort, the host tokens
improved the prediction of survival beyond the predicted lesion burden.
\section{Results}\label{sec:results}

\subsection*{CT representations as lesion and host tokens}

\begin{figure}[t]
\centering
\includegraphics[width=\linewidth]{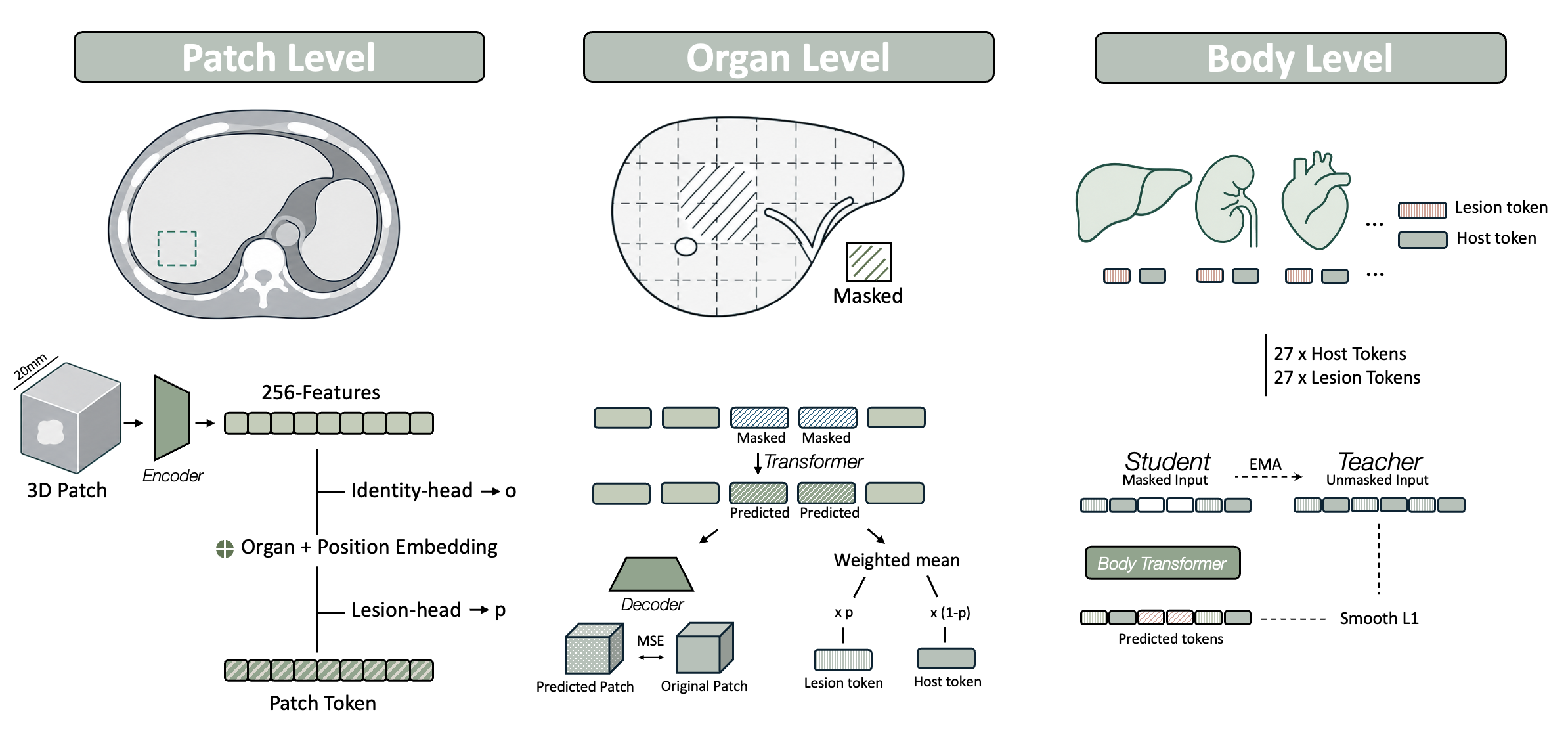}
\caption{\textbf{HOST-CT.} The model follows a three-level anatomical hierarchy to encode a CT
examination. At the patch level, a convolutional encoder turns each patch of 20~mm edge length
into 256 features. An identity head predicts the organ $o$ of the patch, an embedding of the
organ and of the position within it is added, and a lesion head estimates the probability $p$
that the patch contains lesion. At the organ level, a transformer relates the patches of one
organ. During pretraining, masked patches are predicted from the others and reconstructed by a
decoder. Each organ is then summarised by a lesion token and a host token, which are means of
its patch tokens weighted by $p$ and $1-p$, respectively. At the body level, a transformer relates the
lesion and host tokens of all 27 organs and tissues. During pretraining, a student network
predicts the tokens of masked organs, and the targets are provided by a teacher network that
receives the unmasked input and follows the student as an exponential moving average. Decoder,
student and teacher are used in pretraining only.}
\label{fig:model}
\end{figure}

HOST-CT encodes a CT in three steps (Fig.~\ref{fig:model}). A small convolutional encoder turns patches of
$20^3$ voxels, placed on a 2~cm grid, into patch tokens that carry the identity of their
organ and their position within it. For each of 27 organs and tissues, a transformer
relates the patches of that organ, and a lesion head estimates for every patch the
probability that it contains lesion and the fraction of the patch that the lesion
occupies. Each organ is then summarised by two tokens, a host token that averages its
patches in proportion to the probability of normal tissue and a lesion token that averages
them in proportion to the probability of lesion. A second transformer relates the tokens
of all organs across the body.

The model is trained on 43,291 CT examinations without reports or outcome labels. Two
objectives are self-supervised. Hidden patches are reconstructed from the other patches of the
same organ, and hidden organs are predicted from the rest of the body. Automated organ
segmentation provides the anatomical structure during training, and lesion masks from one
dataset supervise the lesion head. At inference the
model can be used in two modes. Patches are assigned to organs either by segmentation or by
the model itself. 

\subsection*{Comparison with image-only foundation models}

\begin{figure}[t]
\centering
\includegraphics[width=\linewidth]{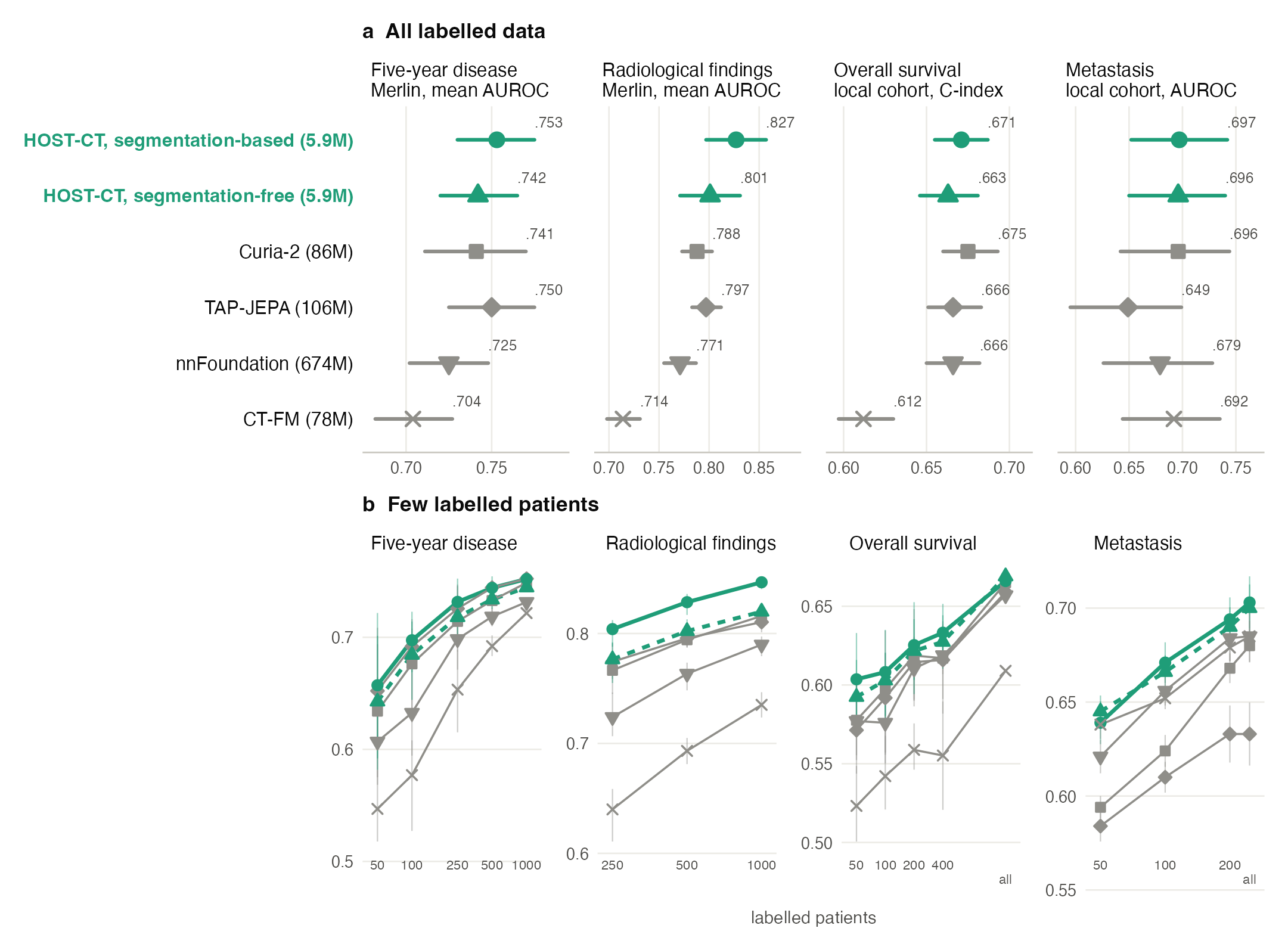}
\caption{\textbf{Comparison with foundation models.} \textbf{a}, Linear probes on
frozen representations for four tasks, with all labelled data. Points show estimates and lines
95\% confidence intervals. The number of parameters of each encoder is given in brackets.
\textbf{b}, The same probes trained on subsets of the labelled patients. Points show the mean
over ten draws. For metastasis, they show the mean over ten test sets.}
\label{fig:benchmark}
\end{figure}

We compared HOST-CT with four CT foundation models trained on images alone, using linear
probes on frozen representations (Fig.~\ref{fig:benchmark}a). On the withheld Merlin examinations, HOST-CT
reached a mean AUROC of 0.753 (95\% CI 0.724 to 0.781) for the five-year onset of six
chronic diseases, level with TAP-JEPA (0.750) and Curia-2 (0.741, difference $-0.012$, $-0.028$ to $+0.004$) and ahead of
nnFoundation (0.725, $-0.028$, $-0.051$ to $-0.007$) and CT-FM (0.704, $-0.049$, $-0.070$ to $-0.026$). For the recognition of 26
radiological findings it reached 0.827 (0.813 to 0.842), ahead of all comparison models
used with their standard embedding, the best of which was TAP-JEPA with 0.797 (difference $-0.030$, $-0.042$ to $-0.018$).

On the local oncology cohort HOST-CT reached a C-index of
0.671 (0.655 to 0.687) for overall survival, level with Curia-2 (0.675), TAP-JEPA (0.666)
and nnFoundation (0.666) and ahead of CT-FM (0.612, difference $-0.058$, $-0.073$ to $-0.044$). For
a first distant metastasis within 6 to 18 months it reached an AUC of 0.697 (0.652 to
0.742), level with Curia-2 (0.696), CT-FM (0.692) and nnFoundation (0.679) and ahead of
TAP-JEPA (0.649, difference $-0.047$, $-0.090$ to $-0.005$). Across the four tasks, HOST-CT had the best mean rank (1.25 in the
segmentation-based and 2.12 in the segmentation-free mode), followed by Curia-2 (2.25). No comparison model was significantly
better than HOST-CT on any task, although these models have between 13 and
114 times as many parameters.

The ranking held when few labelled examples were available (Fig.~\ref{fig:benchmark}b). With 100 labelled
patients from Merlin, HOST-CT reached 0.697 for five-year disease prediction, compared with
0.692 for TAP-JEPA and 0.676 for Curia-2. For finding recognition, which was evaluated from 250
labelled patients on a fixed set of findings, it reached 0.804, compared with 0.774 and 0.767.
In the local cohort, HOST-CT ranked first or level
among the image-only encoders at every training size. For survival it led Curia-2,
TAP-JEPA and nnFoundation by 0.026 to 0.033 with 50 patients, and the encoders converged at
the full pool. For metastasis it led Curia-2 and TAP-JEPA by about 0.05 with 50 to 100
patients, while CT-FM and nnFoundation stayed within 0.02. The metastasis values are means
over ten test splits, between which the estimates varied by about 0.04.

\subsection*{Organ-resolved representation}

\begin{figure}[t]
\centering
\includegraphics[width=0.85\linewidth]{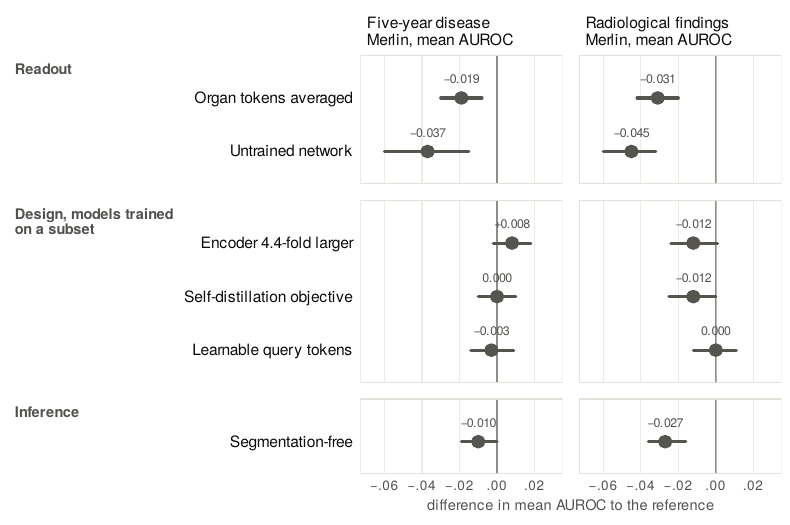}
\caption{\textbf{Determinants of performance.} Difference in mean AUROC to a
reference model on the two Merlin tasks, with 95\% confidence intervals from 1,000 bootstrap
resamples. Readout and inference are compared with the full HOST-CT model in segmentation-based
mode. For design, each variant was trained on 10,000 examinations for 8
epochs and is compared with a reference trained in the same way.}
\label{fig:organ}
\end{figure}

Averaging the 27 host tokens into a single vector reduced the mean AUROC for five-year
disease prediction from 0.753 to 0.734 (difference $-0.019$, 95\% CI $-0.030$ to $-0.008$)
and for finding recognition from 0.827 to 0.797 ($-0.031$, $-0.042$ to $-0.020$;
Fig.~\ref{fig:organ}). In the local cohort, the concordance for overall survival fell from
0.671 to 0.638 ($-0.032$, $-0.043$ to $-0.022$). Keeping the representation resolved by
organ was therefore essential. The benefit of organ resolution was not specific to HOST-CT. Averaging the tokens of TAP-JEPA within the same 27 anatomical classes raised its mean AUROC from 0.797 to 0.833 for the findings and from 0.750 to 0.753 for the five-year diagnoses, which is on par with HOST-CT.

Other design choices had little effect. In models trained on a data subset, enlarging the encoder 4.4-fold (0.753 and 0.793),
replacing the reconstruction objective by self-distillation (0.745 and 0.793) and
replacing the weighted means by learnable query tokens (0.742 and 0.805) each left
performance within the confidence interval of the reference (Supplementary
Table~\ref{tab:s-ablations}). An untrained copy of the network, read out in the same way,
reached 0.716 and 0.782, against 0.753 and 0.827 for the trained model ($-0.037$, $-0.060$ to
$-0.015$, and $-0.045$, $-0.060$ to $-0.032$).

To remove the need for an external segmentation at inference, an identity head learns
during pretraining to assign each patch to its organ from the image and the position of
the patch in the body. On held-out scans it agreed with the
segmentation for 87\% of patches across the 27 organ and tissue classes. When the body was
tiled with patches and the model assigned them itself, performance in the local cohort stayed
close to that with segmentation-based assignment. The concordance for overall survival was 0.663 against
0.671 ($-0.008$, $-0.017$ to $+0.001$) and the AUC for metastasis 0.696 against 0.697
($-0.001$, $-0.025$ to $+0.022$). On the Merlin tasks, the mean AUROC was 0.742 against 0.753
for five-year disease prediction ($-0.010$, $-0.019$ to $0.000$) and 0.801 against 0.827 for finding
recognition ($-0.027$, $-0.036$ to $-0.016$). Consequently, segmentation-free inference came at a cost
for the radiological findings (Fig.~\ref{fig:organ}).

\subsection*{Lesion and host tokens}

\begin{figure}[p]
\centering
\includegraphics[width=\linewidth]{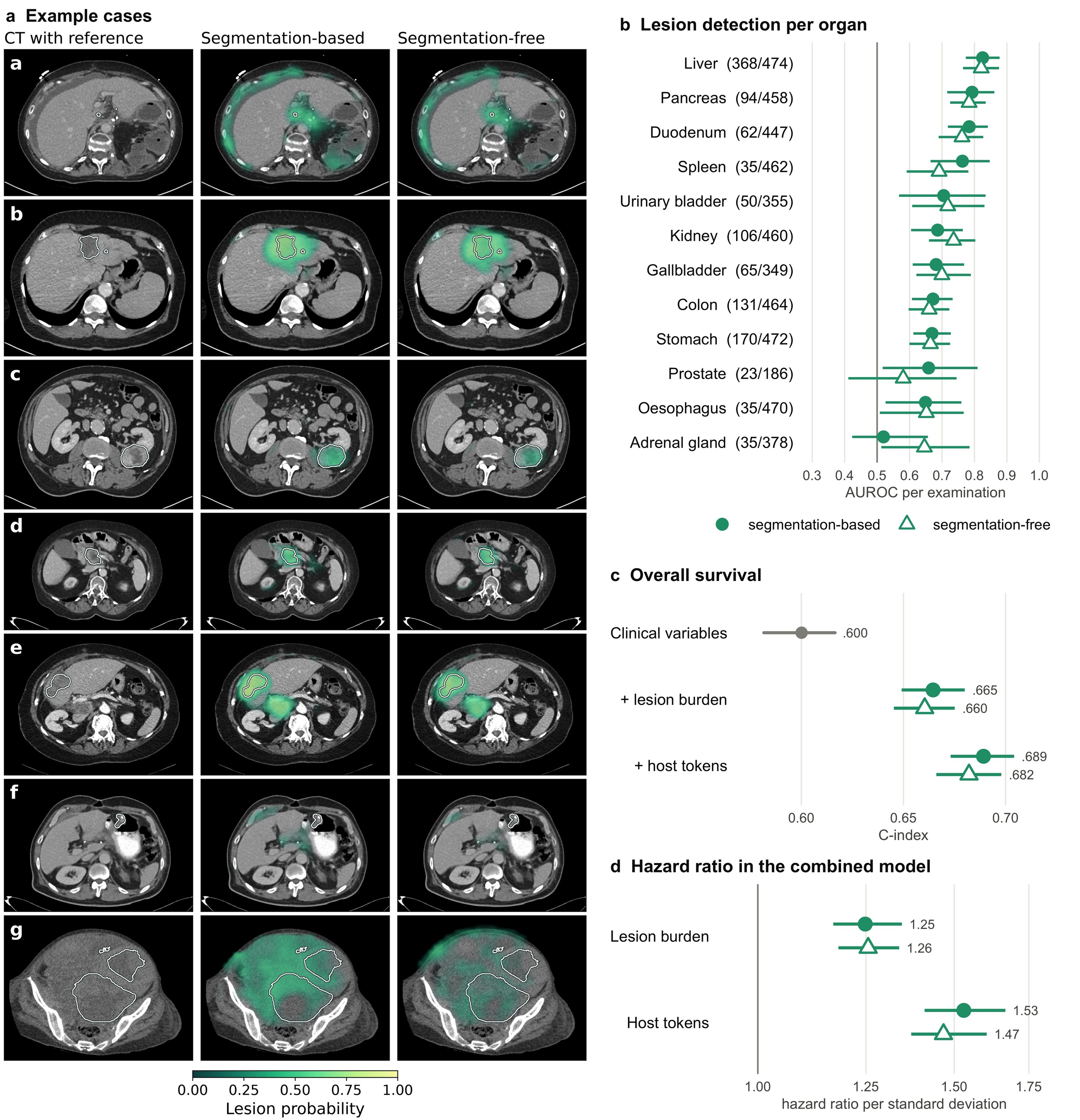}
\caption{\textbf{Lesion and host tokens.} \textbf{a}, Axial CT sections from seven validation
examinations with the reference annotation (white outline) and the lesion probability predicted
by HOST-CT in both inference modes. In cases a, e and g, predictions outside the reference annotation corresponded to
additional lesions on visual review. \textbf{b}, Detection of lesions per examination in the twelve annotated organs.
Numbers in brackets give examinations with a lesion in the organ and examinations in which the
organ was present. \textbf{c}, Concordance for overall survival in the local cohort for Cox
models with clinical variables (age, sex and tumour entity), with the predicted lesion burden
added, and with the host tokens added. \textbf{d}, Hazard ratio per standard deviation of the
lesion burden score and the host score in the model that contains both. Points show estimates
and lines 95\% confidence intervals.}
\label{fig:host}
\end{figure}

Because every patch keeps its position, the lesion probabilities form a map over the
examination (Fig.~\ref{fig:host}a). Lesion detection was evaluated per examination on the 475
validation examinations with lesion annotation, from 250 patients, with the highest
lesion probability within an organ as the score. In the segmentation-based mode, examinations
with and without a lesion in the organ were separated with an AUROC of 0.83 (95\% CI 0.77 to
0.88) for the liver, 0.79 (0.72 to 0.86) for the pancreas and 0.78 (0.72 to 0.84) for the
duodenum, and with 0.52 to 0.76 for the other nine annotated organs (Fig.~\ref{fig:host}b and
Supplementary Table~\ref{tab:s-detection}). The segmentation-free mode gave similar values.

Because HOST-CT separates each organ into a lesion and a host token, it allows us to investigate whether tissue outside the lesions carries prognostic information of its own. In the local
cohort, a model with age, sex and tumour entity reached a concordance of 0.600 for overall
survival. Adding the lesion burden predicted by the model raised it to 0.665, and adding
the host tokens raised it further to 0.689 (difference 0.025, 95\% CI 0.015 to 0.034;
Fig.~\ref{fig:host}c). In this combined model the host score had a hazard ratio of 1.53 per
standard deviation (1.41 to 1.67) and lesion burden one of 1.25 (1.17 to 1.35;
Fig.~\ref{fig:host}d). The result
was similar in the segmentation-free mode, with an increase of 0.022 (0.013 to 0.029) and
a hazard ratio of 1.47 (1.37 to 1.60) for the host score. For metastasis, the host tokens
reached an AUC of 0.697 and the predicted lesion burden alone 0.680, and the two did not
differ significantly ($-0.016$, $-0.069$ to $+0.031$). 

\section{Discussion}\label{sec:discussion}

HOST-CT organises a CT examination along its anatomical hierarchy, from patches to organs
and tissues to the body, and represents each organ and tissue by a lesion token and a host
token. With 5.9 million parameters it was level with or better than image-only foundation
models that are larger by one to two orders of magnitude, across disease onset, radiological
findings, survival and metastasis prediction in two cohorts. Performance was largely preserved without segmentation at inference, when the model assigned the patches to organs itself. The patch-level lesion probabilities yielded lesion maps across each
scan, which detected lesions in the liver, pancreas and duodenum and less reliable in smaller organs. In the oncological cohort, the host tokens carried
prognostic information beyond age, sex, tumour entity and the predicted lesion burden.

Our results align with recent evidence that making anatomy explicit improves CT representations. OrganLens
derives a separate representation for each organ from one shared encoder, and its authors
found that supervision with organ masks contributed the largest gain~\cite{organlens}.
TotalFM encodes organ-separated volumes and argues from efficiency, as we do~\cite{totalfm},
and OWT disentangles the representation of an image into one group of tokens for each
organ~\cite{owt}. These models treat each organ as a single unit, and none separates focal
lesions from the remaining tissue. They also differ in scope, since OrganLens builds on a large vision
transformer for chest CT, TotalFM learns from paired radiology reports, and OWT has been
evaluated on reconstruction, segmentation, retrieval and tumour identification in two organs.
HOST-CT continues the partition inside the organ, into a lesion token and a host token, and
shows that organ-resolved host tokens support clinical endpoints with an encoder of 5.9 million
parameters trained without text. Like OrganLens and OWT, HOST-CT can run without segmentation at
inference.

Averaging the organ tokens into
a single vector reduced performance on the three tasks tested, which aligns with a recent benchmark of
frozen CT encoders, where the loss of small findings was attributed to global
pooling~\cite{chevli2026bigbright}. An untrained copy of the network with the same organ-wise
readout came close to the level of the larger encoders. Conversely, an organ-wise readout raised TAP-JEPA to the level of HOST-CT. Therefore, the anatomical organisation
therefore accounts for a large share of the performance, and the learned features for a
smaller but consistent one. By contrast, the training objective, the capacity of the encoder,
and learnable query tokens made no measurable difference in ablations on a
subset of the data. The same benchmark found that difficulty was set by the contrast and
extent of a finding and not by model capacity, and that an encoder trained with explicit
labels matched or exceeded every self-supervised one~\cite{chevli2026bigbright}. Our results
point the same way from a different side, since for scan-level prediction from frozen features
the structure taken from anatomy accounted for more of the performance than the scale of the
model. 

Continuing the partition inside the organ has two consequences. First, because every patch
keeps its position, the lesion probabilities form a map over the scan. Per examination, the maps detected lesions with an AUROC of 0.83 in the liver, 0.79 in the
pancreas and 0.78 in the duodenum, and detection was weaker in the other annotated organs. The design is in line with nnFoundation, where a convolutional model was strongest on
segmentation and detection and a transformer on global tasks~\cite{nnfoundation}. HOST-CT
assigns the two to different levels of one model, with convolutions for the patch and
attention for the relations within an organ and across the body. Second, each organ and tissue
is separated into a lesion token and a host token, which can be examined separately. In the
oncological cohort, the host tokens improved the prediction of survival beyond age, sex,
tumour entity and the predicted lesion burden, in both inference modes. This is consistent
with the view of cancer as a systemic disease. However, the separation into lesion and host is
a soft weighting. Lesion masks were available for twelve abdominal organs only, so lesions
elsewhere may be assigned to the host token. For metastasis, the host
tokens were not better than the lesion burden alone.

This study has limitations. The Merlin tasks are not an independent test for HOST-CT and
TAP-JEPA, which were both pretrained on examinations from the same institution. The evaluated
examinations were withheld from the pretraining of HOST-CT, but the two models may still be
favoured over encoders that saw no data from this site. The labels were derived from radiology
reports and diagnosis codes without verification against the images. The oncological cohort
is disjoint from the pretraining data and was not seen by any of the encoders, but it comes
from a single centre, and with 372 patients the estimates for metastasis varied by about 0.04
between test splits. All encoders were compared as frozen feature extractors with linear
probes on scan-level tasks. This does not reflect models that are designed for fine-tuning,
and it leaves dense prediction untested. The ablations and the untrained control were run
once, the former on a quarter of the pretraining data. HOST-CT itself depends on an automatic
segmentation during pretraining, its assignment of patches to organs was correct in 87\% of
cases, and without segmentation and can only recognise that an organ is absent indirectly. Finally, the
lesion burden used as a covariate is derived from the predictions of the model.

HOST-CT represents a CT examination as an anatomical hierarchy in which each organ and tissue
is divided into lesion and host. Across two cohorts and four tasks, this representation was
level with or better than image-only encoders that are larger by up to two orders of
magnitude, and it kept its rank when few labelled examinations were available.
Anatomical structure built into the architecture can count for as much as scale. Separating
lesion from host within each organ turns the tissue outside the lesions into a representation
of its own.

\section{Methods}\label{sec:methods}

\subsection*{Datasets}

\textbf{Pretraining data.} HOST-CT was pretrained on 43,291 CT examinations from two
sources: 23,007 examinations of 14,100 patients from CancerVerse~\cite{cancerverse}, and
20,284 examinations from the Merlin dataset~\cite{blankemeier2024merlin}, which comprises
25,494 abdominal and pelvic CT examinations of 18,317 patients acquired between 2012 and
2018 at a single academic centre. The remaining 5,104 Merlin examinations of 3,687
patients were withheld from pretraining and used for evaluation. Of the pretraining examinations,
2,078 (5\%, split by patient) were set aside to monitor the pretraining losses. No
radiology reports, diagnosis codes or outcome labels were used. Organ and tissue masks
were generated with TotalSegmentator~\cite{wasserthal2023totalsegmentator} and merged into
27 organ and tissue classes, including skeletal muscle, three adipose compartments and two
residual regions for thorax and abdomen (Supplementary Table~\ref{tab:s-organs} and Fig.~\ref{fig:model}). Lesion masks were
available for 8,962 CancerVerse examinations. The remaining CancerVerse examinations were
treated as lesion-free and Merlin examinations did not contribute to the lesion loss.

\noindent\textbf{Merlin benchmark.} The withheld examinations were divided at the patient level
into training, validation and test sets for the linear probes (1,361, 1,223 and 2,520
examinations). Tasks were the five-year onset of six chronic diseases and the presence of
26 radiological findings, with the labels provided with the dataset (Supplementary
Table~\ref{tab:s-tasks}). Of the 30 findings, 26 were evaluated. A finding was included when at least 20 positive examinations were available for fitting the probe and the test split contained at least 20 positive and 20 negative examinations. This excluded thrombosis, abdominal aortic aneurysm, hepatic steatosis and free air.

\noindent\textbf{Local oncology cohort.} For independent evaluation we used a retrospective cohort
of patients with solid malignancies, predominantly colorectal, lung, upper
gastrointestinal, pancreatic and hepatobiliary cancer, who underwent CT at a tertiary cancer centre. The analysis set comprised 6,386 examinations of 2,716 patients (median 2 examinations per
patient), of whom 1,248 died during follow-up. Overall survival was measured from the date
of each examination. Metastasis prediction was restricted to examinations of patients
without distant metastases at imaging and with follow-up through the prediction window
(833 examinations, 372 patients). The endpoint was a first distant metastasis between 180
and 545 days after the examination. Earlier events were excluded as they are likely
to have been present but undetected at imaging.

\subsection*{HOST-CT architecture}

\textbf{Input.} Each CT was resampled to 1~mm isotropic resolution in RAS orientation.
Patch centres were placed on a 2~cm grid, and a patch of $20^3$ voxels was extracted at each
centre with two intensity channels, a soft-tissue window ($-160$ to 240~HU) and a wide
window ($-1000$ to 1000~HU), each scaled to $[0, 1]$. Every patch is assigned to one of 27
organ and tissue classes, as described under organ assignment. The model receives no
segmentation mask as input.

\noindent\textbf{Patch level.} A three-stage 3D convolutional encoder (32, 64 and 128 channels, two
$3^3$ convolutions per stage with batch normalisation and GELU, stride 2 from the second
stage) maps each patch to a feature map, which is pooled by concatenating its global mean
and maximum and projected to a 256-dimensional feature $f$. Batch normalisation rather
than per-patch normalisation preserves absolute attenuation. A learned organ embedding and
an embedding of the patch's position relative to the centre of its organ are added to $f$
to give the patch token. A lesion head
predicts for every patch the probability $p$ that it contains lesion tissue, together with
the lesion fraction.

\noindent\textbf{Organ and body level.} The patch tokens of each organ are processed by a two-layer
transformer (8 heads, pre-normalisation) that attends only within the organ. For each organ, a host token is formed as the mean of its
contextualised patch tokens weighted by $1-p$, and a lesion token as the mean weighted by
$p$. When the predicted lesion mass of an organ is small, its lesion token is blended into
a learned organ-specific token that represents the absence of a lesion. The resulting 27
host and 27 lesion tokens, each with a learned embedding for organ and token type, are
then processed jointly by a four-layer transformer in which all tokens of an examination
attend to each other. Organs outside the field of view are excluded by the attention mask.

\noindent\textbf{Organ assignment.} During pretraining, each patch is assigned to the class that
covers its centre in the TotalSegmentator masks. An identity head is trained in parallel to
predict this class from the image feature $f$ and the normalised position of the patch in
the body. At inference we evaluated two modes. In the segmentation-based mode, patches are
assigned by the TotalSegmentator masks as in pretraining. In the segmentation-free mode,
all patches with a mean attenuation above $-500$~HU are assigned to the class predicted by
the identity head, with at most 400 patches per class, so that no segmentation is required.
Unless stated otherwise, results refer to the segmentation-based mode.

The encoder used at inference has 5.9M parameters. During pretraining, a decoder and
prediction heads bring the total to 10.3M trainable parameters. These components are
discarded afterwards.

\subsection*{Pretraining}

One training example is one CT, from which up to 32 patches per organ (16 for muscle,
adipose tissue and skeleton) are drawn without overlap. In organs containing lesions,
about a quarter of the draws are taken from patches that contain lesion. The model is
trained by minimising the sum of five terms, an organ term, a body term, a lesion term, an
identity term and a regularisation term. The first two terms are self-supervised. For the organ term, 40\% of the patches of each
organ are replaced by a mask token, and a lightweight convolutional decoder reconstructs
the two intensity channels of the hidden patches, standardised per patch, from their tokens
after the organ level (mean squared error). A hidden patch must therefore be inferred from
the other patches of the same organ. For the body term, the host and lesion tokens of
selected organs are replaced by a mask token. A teacher network, an exponential moving
average of the student with momentum 0.996, encodes the same examination without masking,
and the body transformer followed by a prediction head predicts the layer-normalised
tokens that the teacher produces for the hidden organs before the body level (smooth L1
loss). A hidden organ must therefore be inferred from the rest of the body. Organs are
hidden by one of four schemes, namely one or two random organs (probability 0.4), an
anatomical group such as the gastrointestinal tract (0.2), the organs that can carry
lesions together with all lesion tokens (0.25), or the body-composition compartments
(0.15).

The remaining terms use the masks. The lesion head is trained with a focal loss on
whether a patch contains lesion and a binary cross-entropy on the fraction of lesion
voxels in the patch, only on examinations with lesion annotation. Lesions are annotated in
12 abdominal organs. In all other classes, a patch without a lesion mask is not a reliable
negative, and such patches enter the loss with a reduced weight. The identity head is
trained with cross-entropy against the TotalSegmentator class of each patch. Finally, the
variance and covariance terms of VICReg~\cite{bardes2022vicreg} are applied to the patch
and host tokens of the student to prevent representational collapse.

The model was trained with AdamW (learning rate $3 \times 10^{-4}$, weight decay 0.05, one
epoch of linear warm-up followed by cosine decay) and a batch size of six examinations in
mixed precision on one NVIDIA H200 GPU. Training was planned for 15 epochs and took 28 hours. The checkpoint with the
highest patch-level lesion AUROC on the validation examinations, after 12 epochs, was used for all analyses. All loss weights and
hyperparameters are listed in Supplementary Table~\ref{tab:s-hyper}.

\subsection*{Evaluation}

We compared HOST-CT with CT foundation models trained on images alone, namely
CT-FM~\cite{pai2025ctfm}, nnFoundation~\cite{nnfoundation}, Curia-2~\cite{curia2}
and TAP-JEPA~\cite{tapjepa}. We used the public weights and the
preprocessing recommended by the authors. Each of these models yields one embedding per examination (Supplementary Table~\ref{tab:s-models}).
For TAP-JEPA we additionally evaluated an organ-wise readout, in which its tokens were averaged within each of the 27 classes of HOST-CT using the same segmentation.
For nnFoundation we used the transformer variant, which its authors report as the stronger
model for global tasks and for use without fine-tuning~\cite{nnfoundation}.
VoCo-B~\cite{wu2024voco} was also evaluated but is not reported, because its frozen features
performed below a model of age and sex on the Merlin tasks, which indicates that our feature
extraction does not reflect the intended use of the model.

All encoders were frozen. For HOST-CT, every examination was encoded once on the full
2~cm grid without augmentation, and the representation was formed from 27
host tokens before the body level, with an indicator for organs outside the field of
view. 

Binary endpoints were modelled with L2-regularised logistic regression and survival with
ridge-penalised Cox regression on standardised features. On Merlin, the regularisation
strength was selected on the validation set and performance is reported on the test set.
In the local cohort, we used five-fold cross-validation with folds split by patient, an
inner cross-validation for the regularisation strength, and report out-of-fold
predictions.

To assess label efficiency on Merlin, we drew $N \in \{50, 100, 250, 500, 1000\}$ patients
from the probe training set ten times, with identical draws for all encoders, and
evaluated on the fixed test set. For finding recognition, we report the 14 findings that could be evaluated in every draw of
250 patients for every encoder, at $N \in \{250, 500, 1000\}$. In the local cohort, one third of the patients, stratified
by outcome, formed a fixed test set, and $N \in \{50, 100, 200, 400\}$ patients were drawn
from the remainder. For metastasis, where the cohort is small, this was repeated with ten
different test sets and $N \in \{50, 100, 200\}$, and the results were averaged.

\subsection*{Lesion detection}

Lesion detection was evaluated on the validation examinations of the dataset with
lesion annotation. Only examinations with a lesion map were used, so that an organ without
annotated lesion counts as lesion-free. For each examination and each of the twelve annotated
organs, the score was the highest lesion probability among the patches of that organ. An organ
was considered to contain a lesion if the lesion occupied more than 0.5\% of at least one of
its patches. In both inference modes, the presence of the organ and of a lesion were taken from
the segmentation and the annotation, and only the assignment of patches to the organ differed.
Confidence intervals were obtained by bootstrap over patients. The checkpoint had been selected on the same
examinations, so these results are not an independent test of detection performance.

\subsection*{Host tokens and lesion burden}

To test whether the host tokens carry prognostic information beyond lesion burden, we
computed two out-of-fold risk scores for overall survival in the local cohort with
ridge-penalised Cox regression. The first score used the model-predicted lesion burden,
defined for each organ as the mean predicted lesion probability over its patches. The second
used the host tokens. Both scores were entered into unpenalised Cox models together with
age, sex and tumour entity, and hazard ratios are reported per standard deviation of each
score.

\subsection*{Ablations}

All ablations were trained from scratch on a fixed subset of 10,000 pretraining
examinations for 8 epochs and compared with a reference model trained under the same
conditions. We enlarged the encoder 4.4-fold, replaced the reconstruction
objective by self-distillation in the style of iBOT~\cite{zhou2022ibot}, and replaced the
weighted means by several learnable query tokens per organ, with their number scaled to
organ size. As a further control, a network with the architecture of HOST-CT and randomly
initialised weights was evaluated with the same readout, after the statistics of its
normalisation layers had been estimated on 200 pretraining examinations.

\subsection*{Statistical analysis}

Discrimination is reported as the area under the receiver operating characteristic curve
or as Harrell's concordance index, with 95\% confidence intervals from 1,000 bootstrap
resamples at the patient level. For tasks with several endpoints, the mean over endpoints
was bootstrapped jointly. Encoders were compared on paired resamples. In the local cohort,
comparisons were restricted to the examinations for which every encoder returned an
embedding. A difference was considered significant if its confidence interval excluded
zero. No correction for multiple comparisons was applied.

\section*{Data availability}
The Merlin and CancerVerse datasets are publicly available from their providers under the
respective data use agreements~\cite{blankemeier2024merlin,cancerverse}. The data of the local
oncology cohort contain protected health information and cannot be shared publicly under the
EU General Data Protection Regulation. 

\section*{Code availability}
The source code for pretraining, inference and evaluation will be made publicly available at
\url{https://github.com/sziegelmayer/HOST-CT} upon publication. The model weights of HOST-CT will be
deposited at Zenodo upon publication.

\bibliographystyle{unsrtnat}
\bibliography{references}

\clearpage
\appendix
\section*{Supplementary Information}
\renewcommand{\thetable}{S\arabic{table}}
\renewcommand{\thefigure}{S\arabic{figure}}
\setcounter{table}{0}
\setcounter{figure}{0}

\begin{table}[h]
\centering
\caption{\textbf{Organ and tissue classes of HOST-CT.} The 27 classes are merged from the
TotalSegmentator output. Lesion annotations are available for 12 classes.}
\label{tab:s-organs}
\small
\begin{tabular}{lp{0.55\linewidth}l}
\toprule
Group & Class & Lesion annotation \\
\midrule
Solid organs & liver, spleen, kidney, adrenal gland, pancreas & yes \\
             & thyroid, lung, heart & no \\
Hollow organs & gallbladder, stomach, duodenum, colon, oesophagus, urinary bladder & yes \\
              & small bowel & no \\
Pelvis & prostate & yes \\
Vessels & aorta, other vessels & no \\
Bone & lumbar spine, thoracic spine, remaining skeleton & no \\
Body composition & skeletal muscle, subcutaneous fat, torso fat, intermuscular fat & no \\
Residual regions & remaining thorax, remaining abdomen & no \\
\bottomrule
\end{tabular}
\end{table}

\begin{table}[h]
\centering
\caption{\textbf{Tasks of the Merlin benchmark.} Number of examinations available for
fitting the linear probes (training and validation), in the test set, and positive cases
in the test set.}
\label{tab:s-tasks}
\small
\begin{tabular}{lrrr}
\toprule
Task & Training and validation & Test & Positive in test \\
\midrule
\multicolumn{4}{l}{\textit{Onset within five years}} \\
Cardiovascular disease & 849 & 856 & 253 \\
Ischaemic heart disease & 878 & 878 & 176 \\
Hypertension & 620 & 602 & 181 \\
Diabetes mellitus & 760 & 764 & 131 \\
Chronic kidney disease & 862 & 854 & 139 \\
Osteoporosis & 854 & 830 & 79 \\
\midrule
\multicolumn{4}{l}{\textit{Radiological findings}} \\
Submucosal oedema & 155 & 147 & 78 \\
Renal hypodensities & 724 & 747 & 50 \\
Aortic valve calcification & 74 & 65 & 33 \\
Coronary calcification & 217 & 214 & 27 \\
Metastatic disease & 92 & 77 & 22 \\
Pancreatic atrophy & 1{,}703 & 1{,}642 & 81 \\
Renal cyst & 963 & 985 & 262 \\
Osteopenia & 623 & 589 & 80 \\
Surgically absent gallbladder & 1{,}515 & 1{,}504 & 401 \\
Atelectasis & 938 & 949 & 452 \\
Anasarca & 1{,}205 & 1{,}130 & 168 \\
Hiatal hernia & 1{,}096 & 1{,}054 & 153 \\
Lymphadenopathy & 121 & 132 & 23 \\
Prostatomegaly & 666 & 621 & 35 \\
Biliary ductal dilation & 145 & 117 & 24 \\
Cardiomegaly & 211 & 198 & 50 \\
Splenomegaly & 1{,}699 & 1{,}657 & 58 \\
Hepatomegaly & 619 & 583 & 28 \\
Atherosclerosis & 465 & 466 & 440 \\
Ascites & 306 & 242 & 168 \\
Pleural effusion & 686 & 699 & 424 \\
Appendicitis & 45 & 50 & 22 \\
Gallstones & 193 & 203 & 77 \\
Hydronephrosis & 1{,}108 & 1{,}074 & 63 \\
Bowel obstruction & 736 & 678 & 42 \\
Fracture & 198 & 175 & 76 \\
\bottomrule
\end{tabular}
\end{table}

\begin{table}[h]
\centering
\caption{\textbf{Hyperparameters of HOST-CT.}}
\label{tab:s-hyper}
\small
\begin{tabular}{lp{0.52\linewidth}}
\toprule
Setting & Value \\
\midrule
\multicolumn{2}{l}{\textit{Input}} \\
Resolution, orientation & 1~mm isotropic, RAS \\
Patch size, grid & $20^3$ voxels, 2~cm \\
Intensity windows & $-160$ to 240~HU and $-1000$ to 1000~HU \\
\multicolumn{2}{l}{\textit{Model}} \\
Convolutional encoder & 3 stages, 32/64/128 channels, 2 convolutions per stage \\
Token dimension & 256 \\
Organ transformer & 2 layers, 8 heads \\
Body transformer & 4 layers, 8 heads \\
Parameters at inference / in pretraining & 5.9M / 10.3M \\
\multicolumn{2}{l}{\textit{Pretraining}} \\
Patches per organ and examination & 32 (16 for muscle, adipose tissue and skeleton) \\
Share of patches drawn from lesions & 0.25 \\
Masked patches per organ & 40\% \\
Body masking schemes & random organs 0.4, group 0.2, lesion-bearing organs 0.25, body composition 0.15 \\
Teacher momentum & 0.996 \\
Loss weights & organ 1, body 1, lesion presence 1, lesion fraction 0.5, identity 1 \\
Regularisation weights & variance 1, covariance 0.04 \\
Lesion presence threshold & lesion fraction above 0.005 \\
Weight of negatives outside annotated organs & 0.2 \\
Focal loss & $\gamma = 2$, $\alpha = 0.5$ \\
Optimiser & AdamW, learning rate $3 \times 10^{-4}$, weight decay 0.05 \\
Schedule & 1 epoch linear warm-up, cosine decay \\
Batch size & 6 examinations \\
Epochs & 15 planned, 14 run, checkpoint after 12 \\
Hardware & one NVIDIA H200, about 28 hours \\
\bottomrule
\end{tabular}
\end{table}

\begin{table}[h]
\centering
\caption{\textbf{Comparison encoders.}}
\label{tab:s-models}
\small
\begin{tabular}{llll}
\toprule
Model & Parameters & Input & Embedding used \\
\midrule
HOST-CT & 5.9M & $20^3$ patches, 1~mm & 27 host tokens, 256 dimensions each \\
TAP-JEPA & 106M & 1 $\times$ 1 $\times$ 1.5~mm, body crop & mean of tokens, 768 dimensions \\
Curia-2 & 86M & axial slices every 5~mm & mean of slice embeddings, 768 dimensions \\
CT-FM & 78M & native resolution, body crop & mean of the last encoder stage, 512 dimensions \\
nnFoundation (ViT) & 674M & 1~mm, $192^3$ windows & weighted mean of tokens, 1,056 dimensions \\
\bottomrule
\end{tabular}
\end{table}

\begin{table}[h]
\centering
\caption{\textbf{Ablations.} Mean AUROC on the Merlin test set for models trained on
10,000 examinations for 8 epochs. Differences are relative to the reference, with 95\%
confidence intervals from 1,000 bootstrap resamples.}
\label{tab:s-ablations}
\small
\resizebox{\linewidth}{!}{%
\begin{tabular}{lcccc}
\toprule
 & \multicolumn{2}{c}{Five-year disease} & \multicolumn{2}{c}{Findings} \\
Variant & AUROC & Difference & AUROC & Difference \\
\midrule
Reference & 0.745 & & 0.805 & \\
Encoder 4.4-fold larger & 0.753 & $+0.008$ ($-0.002$ to $+0.018$) & 0.793 & $-0.012$ ($-0.024$ to $+0.001$) \\
Self-distillation objective & 0.745 & $0.000$ ($-0.010$ to $+0.010$) & 0.793 & $-0.012$ ($-0.025$ to $0.000$) \\
Learnable query tokens & 0.742 & $-0.003$ ($-0.014$ to $+0.009$) & 0.805 & $0.000$ ($-0.012$ to $+0.011$) \\
\midrule
Reference, tokens averaged & 0.729 & $-0.016$ ($-0.026$ to $-0.004$) & 0.770 & $-0.035$ ($-0.048$ to $-0.023$) \\
\bottomrule
\end{tabular}}
\end{table}

\begin{table}[h]
\centering
\caption{\textbf{Lesion detection per examination.} AUROC for the presence of a lesion in each
annotated organ on 475 validation examinations with lesion annotation (250 patients), with the
highest lesion probability within the organ as the score. 95\% confidence intervals from a
bootstrap over patients.}
\label{tab:s-detection}
\small
\begin{tabular}{lccc}
\toprule
Organ & With lesion / examinations & Segmentation-based & Segmentation-free \\
\midrule
Liver & 368 / 474 & 0.83 (0.77 to 0.88) & 0.82 (0.76 to 0.88) \\
Pancreas & 94 / 458 & 0.79 (0.72 to 0.86) & 0.78 (0.73 to 0.83) \\
Duodenum & 62 / 447 & 0.78 (0.72 to 0.84) & 0.76 (0.69 to 0.83) \\
Spleen & 35 / 462 & 0.76 (0.66 to 0.85) & 0.69 (0.59 to 0.78) \\
Urinary bladder & 50 / 355 & 0.71 (0.57 to 0.83) & 0.72 (0.61 to 0.83) \\
Kidney & 106 / 460 & 0.69 (0.60 to 0.76) & 0.74 (0.66 to 0.80) \\
Gallbladder & 65 / 349 & 0.68 (0.61 to 0.77) & 0.70 (0.62 to 0.79) \\
Colon & 131 / 464 & 0.67 (0.61 to 0.73) & 0.66 (0.60 to 0.72) \\
Stomach & 170 / 472 & 0.67 (0.61 to 0.73) & 0.66 (0.60 to 0.72) \\
Prostate & 23 / 186 & 0.66 (0.52 to 0.81) & 0.58 (0.41 to 0.74) \\
Oesophagus & 35 / 470 & 0.65 (0.53 to 0.76) & 0.65 (0.51 to 0.77) \\
Adrenal gland & 35 / 378 & 0.52 (0.42 to 0.66) & 0.65 (0.51 to 0.78) \\
\bottomrule
\end{tabular}
\end{table}


\end{document}